\documentclass[sigconf]{acmart}

\setcopyright{acmcopyright}
\acmConference[CSAI 2026]{The 10th International Conference on Computer Science and Artificial Intelligence}{December 18--21, 2026}{Beijing, China}
\acmYear{2026}
\acmDOI{}

\usepackage{algorithmic}
\usepackage{comment}
\usepackage{balance}
\begin{document}
\raggedbottom

\title{IntentSep: Semantic Intent-Guided Speech Separation with Contrastive Alignment}

\author{Sk Ahammad Fahad}
\affiliation{%
  \institution{Singapore Institute of Technology}
  \country{Singapore}
}
\email{2303732@sit.singaporetech.edu.sg}
\orcid{0000-0003-4211-3911}

\author{Akshita Abrol}
\affiliation{%
  \institution{Singapore Institute of Technology}
  \country{Singapore}
}
\email{akshita.abrol@singaporetech.edu.sg}

\author{Yu Haotong}
\affiliation{%
  \institution{Singapore University of Social Sciences}
  \country{Singapore}
}
\email{2302705@sit.singaporetech.edu.sg}

\author{Rajesh Gupta}
\affiliation{%
  \institution{Marwadi University}
  \department{Department of CE--AI and Big Data}
  \city{Rajkot}
  \country{India}
}
\email{rajesh.gupta@marwadieducation.edu.in}

\author{Wen Shan}
\affiliation{%
  \institution{Singapore University of Social Sciences}
  \country{Singapore}
}
\email{viviensw@suss.edu.sg}

\author{Zhengkui Wang}
\authornote{Corresponding author.}
\affiliation{%
  \institution{Singapore Institute of Technology}
  \country{Singapore}
}
\email{Zhengkui.Wang@SingaporeTech.edu.sg}

\begin{abstract}
Existing speech separation systems predominantly rely on low-level acoustic cues such as speaker identity, pitch, and timbre, limiting their ability to separate overlapping speech in real-world conversations where speakers are better distinguished by their communicative roles than by voice characteristics. In scenarios such as healthcare consultations, classroom interactions, and business meetings, successful separation often requires understanding what role each speaker is performing---for example, asking questions, giving instructions, narrating events, or providing information---rather than relying solely on acoustic differences. To address this limitation, we propose IntentSep, a semantic-guided speech separation framework that incorporates high-level communicative intent as an additional supervisory signal for source separation. Unlike conventional approaches that depend exclusively on acoustic representations, IntentSep leverages large language models (LLMs) to infer speaker intent from transcripts, encodes intent descriptions into semantic embeddings, and injects them into a SepFormer backbone through Feature-wise Linear Modulation (FiLM). Furthermore, we introduce a contrastive audio-text alignment objective that encourages separated speech to remain semantically consistent with the intended communicative role, enabling joint optimization of acoustic fidelity and semantic discrimination. Experiments on Libri2Mix demonstrate that IntentSep consistently improves speech separation performance, achieving a 0.60 dB SI-SDRi gain over the SepFormer baseline while requiring only modest additional parameters. Beyond quantitative improvements, our results demonstrate that high-level semantic priors provide complementary information to acoustic features, establishing semantic-guided speech separation as a promising direction for next-generation conversational AI systems operating in healthcare, education, and collaborative environments.

\end{abstract}

\keywords{speech separation, semantic conditioning, FiLM, contrastive learning, large language models, intent classification}

\maketitle

\ccsdesc[500]{Computing methodologies~Speech recognition}
\ccsdesc[300]{Computing methodologies~Neural networks}

\section{Introduction}

Speech separation, the task of recovering individual speakers from an overlapped audio mixture, is a fundamental problem in speech processing and serves as a key enabling technology for automatic speech recognition (ASR), meeting transcription, speaker diarisation, hearing assistance, and conversational AI. Despite remarkable progress achieved by deep neural architectures over the past decade, robust separation remains challenging in realistic conversational environments where multiple speakers exhibit similar acoustic characteristics, overlap extensively, or interact under noisy conditions. In these situations, relying solely on acoustic information is often insufficient for reliably disentangling individual speech signals.

Recent advances in neural speech separation have focused primarily on improving acoustic representation learning. Representative architectures such as Conv-TasNet~\cite{luo2019convtasnet} and SepFormer~\cite{subakan2021sepformer} learn increasingly powerful temporal representations directly from raw waveforms, achieving impressive performance on benchmark datasets. Nevertheless, these methods share a common assumption: speaker separation is treated purely as an acoustic discrimination problem. Consequently, they attempt to distinguish speakers using low-level characteristics such as pitch, timbre, energy, or temporal patterns, while largely ignoring the rich semantic information naturally present in human conversations. As a result, separation performance can deteriorate when speakers possess similar vocal characteristics or when acoustic cues alone are insufficient to resolve ambiguity.

Human auditory perception operates fundamentally differently. Cognitive studies have shown that listeners separate overlapping speech by jointly exploiting acoustic, contextual, and semantic information rather than relying exclusively on voice characteristics~\cite{mesgarani2012selective}. During a conversation, humans naturally infer who is asking questions, giving instructions, explaining facts, or narrating events, and use these communicative roles to guide auditory attention. Such high-level semantic reasoning provides complementary information that remains available even when acoustic differences become weak or ambiguous.

This observation motivates a fundamental question:
\textit{Can high-level semantic understanding complement acoustic modeling to improve neural speech separation?}

We argue that the next generation of speech separation systems should move beyond purely signal-level reasoning toward \emph{semantic-guided speech separation}, where semantic priors provide additional constraints for resolving ambiguous mixtures. Instead of relying solely on how speakers sound, separation should also exploit \emph{what communicative role each speaker is performing}.

Communicative intent is particularly attractive as a semantic prior because it is both expressive and broadly applicable across real-world conversational scenarios. For example, during a hospital consultation, a physician typically gives instructions while a patient describes symptoms. In classroom discussions, teachers explain concepts whereas students ask questions. During business meetings, presenters provide information while participants seek clarification. Although speakers in these scenarios may share similar vocal characteristics, they exhibit distinct communicative intentions that provide strong semantic cues for source separation. Unlike speaker identity or pitch, communicative intent reflects discourse-level semantics that are largely invariant to individual voices, making it a robust complementary signal for distinguishing overlapping speakers.

Motivated by this insight, we propose \textbf{IntentSep}, a semantic-guided speech separation framework that integrates large language models (LLMs) with end-to-end neural source separation. Instead of conditioning the separation network on detailed transcripts or handcrafted acoustic descriptors, IntentSep first employs GPT-4o-mini to infer each speaker's communicative intent from transcript-level semantics. The inferred intent is transformed into dense semantic embeddings using Sentence-BERT~\cite{reimers2019sentencebert}, injected into a SepFormer backbone through Feature-wise Linear Modulation (FiLM)~\cite{perez2018film}, and further reinforced via a contrastive audio--text alignment objective based on frozen CLAP~\cite{elizalde2023clap} representations. A staged curriculum learning strategy progressively introduces semantic supervision, enabling stable joint optimization of acoustic separation and semantic alignment.

Unlike previous speech separation methods that primarily exploit acoustic information or speaker-specific descriptions, IntentSep introduces a new paradigm that jointly reasons over acoustic evidence and high-level communicative semantics. This semantic conditioning enables the separator to resolve ambiguities that cannot be distinguished using acoustic features alone while remaining architecture-agnostic and requiring no reference speaker signals during inference.

The main contributions of this work are summarized as follows:

\begin{itemize}
\item We introduce \textbf{semantic-guided speech separation}, a new formulation that incorporates communicative intent as a high-level semantic prior for neural source separation, extending conventional acoustic-only separation toward semantic-aware conversational understanding.

\item We propose \textbf{IntentSep}, a novel framework that integrates LLM-derived intent reasoning, semantic feature modulation through FiLM, and contrastive audio--text alignment into an end-to-end speech separation architecture.

\item We demonstrate that semantic guidance consistently improves separation quality, achieving a 0.60 dB SI-SDRi improvement over the SepFormer baseline with only modest computational overhead, while simultaneously improving semantic consistency between separated speech and communicative intent.

\item Our results demonstrate that high-level semantic priors provide information complementary to acoustic cues, suggesting a promising direction toward more robust, interpretable, and context-aware speech separation systems for conversational AI applications including healthcare, education, and intelligent meeting assistants.
\end{itemize}

\section{Related Work}

\subsection{Acoustic-Only Speech Separation}
State-of-the-art speech separation models such as Conv-TasNet~\cite{luo2019convtasnet} and SepFormer~\cite{subakan2021sepformer} operate using only acoustic input. Conv-TasNet performs separation directly in the time domain through stacked convolutional blocks, while SepFormer employs a dual-path Transformer architecture to model both short- and long-range temporal dependencies. Although SepFormer achieves impressive results on standard benchmarks, its core limitation lies in its exclusive reliance on acoustic features~\cite{abrol2025robustspeech}. In cases where multiple speakers exhibit highly overlapping vocal characteristics or when contextual cues are sparse, the model struggles to disentangle sources effectively.

\subsection{Context-Aware ASR and Multimodal Fusion}
ASR systems like Whisper~\cite{radford2023whisper} incorporate limited contextual awareness through multitask training but do not explicitly leverage speaker intent or communicative role. Other multimodal approaches have attempted to enrich speech processing by injecting visual cues into acoustic models~\cite{abrol2025robustavsr}. Some works have also use textual cues with acoustic models for instance by integrating BERT embeddings into encoders~\cite{futami2020bertasr}, or by conditioning target speaker extraction (TSE) models on prompt-level information.

A notable example is the framework(Style-TSE) in~\cite{huo2025styletse}, which guides separation using textual descriptions of vocal characteristics such as ``the speaker is using a high-pitched voice.'' These cues are injected into intra-transformer blocks, allowing focus on frame-level acoustic features like pitch and prosody. However, Style-TSE is designed for fine-grained acoustic conditioning and lacks the semantic scope to align intent-based descriptions (e.g., ``the speaker is narrating a story'') with global speaker characteristics.

For semantic conditioning, two architectural paradigms exist: cross-attention and feature-wise modulation. Cross-attention allows fine-grained, token-level alignment between text and audio but introduces computational overhead and training instability. Feature-wise Linear Modulation (FiLM)~\cite{perez2018film}, in contrast, applies learned affine transformations conditioned on auxiliary inputs, offering a simpler and more stable alternative. FiLM can be initialized to identity transformation (scale=1, shift=0), ensuring the model starts from the acoustic baseline and gradually learns semantic guidance. We adopt FiLM conditioning for its simplicity, stability, and compatibility with end-to-end training.

\subsection{Semantic Embeddings in Speech Systems}
Recent work has explored using language models to extract semantic representations from transcripts or prompts. However, their application in speech separation remains limited, with most approaches relying on short, local cues or detailed acoustic descriptors. In IntentSep, we classify speaker communicative intent into broad categories using GPT-4o-mini and encode them using Sentence-BERT~\cite{reimers2019sentencebert}, which excels at capturing semantic similarity for abstract concepts. This intent-based approach enables separation based on communicative role rather than surface content, making it particularly suitable for scenario-based applications.

\section{System Architecture}
\begin{figure*}[t]
    \centering
    \includegraphics[width=0.97\textwidth]{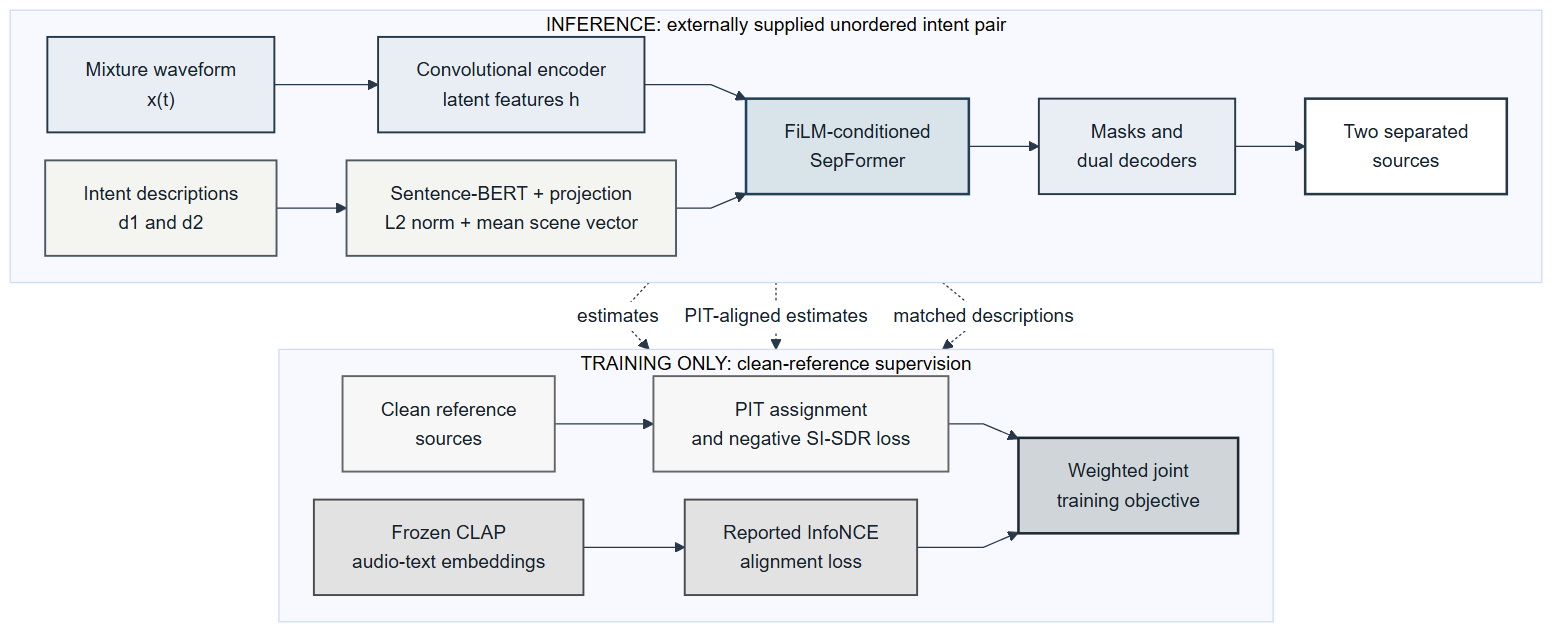}
    \caption{IntentSep inference and training paths.}
    \Description{Architecture diagram showing the IntentSep inference path (mixture encoding, FiLM conditioning, dual-path separation, two outputs) and the training-only path (PIT-aligned SI-SDR and frozen-CLAP InfoNCE supervision).}
    \label{fig:architecture}
\end{figure*}

IntentSep extends the SepFormer~\cite{subakan2021sepformer} architecture with intent-based semantic conditioning and contrastive audio--text supervision. Figure~\ref{fig:architecture} separates the inference and training paths. In the upper inference path, an externally supplied unordered pair of intent descriptions is encoded by Sentence-BERT, pooled into a scene-level representation, and applied to the separator through FiLM conditioning. The lower training-only path combines PIT-aligned SI-SDR supervision with frozen-CLAP InfoNCE alignment; the clean references and CLAP supervision are not required during inference.

\subsection{Audio Encoder and Dual-Path Transformer}
The input mixture waveform $x(t)$ is first encoded into a time-domain latent representation using a 1-D convolutional encoder. The resulting representation is then segmented into overlapping chunks and processed using SepFormer's dual-path strategy:
\begin{itemize}
    \item \textbf{Intra-Chunk Transformer:} Processes each chunk locally to capture fine-grained temporal dependencies.
    \item \textbf{Inter-Chunk Transformer:} Connects information across chunks to model long-range temporal context.
\end{itemize}
Semantic guidance is injected once, at the boundary between the audio encoder and the dual-path mask estimation network (detailed in Section III-C), since this is the point where a single shared representation is available for both speakers before the network begins to estimate per-speaker masks.

\subsection{Text Embedding Module: Sentence-BERT}
To generate semantic representations from intent-based textual descriptions, we employ Sentence-BERT~\cite{reimers2019sentencebert}, specifically the \texttt{all-mpnet-\allowbreak base-v2} variant, which produces 768-dimensional embeddings optimized for semantic similarity. Unlike CLAP text encoders---which are optimized for acoustic-level audio-caption alignment (e.g., ``sound of rain,'' ``loud music'')---Sentence-BERT excels at encoding abstract semantic concepts such as ``person asking questions'' or ``speaker narrating a story.''

The Sentence-BERT embeddings are projected to 256 dimensions via a learnable linear layer to match the audio feature dimensionality, and L2-normalized for stable cosine similarity computation during contrastive learning. During training, the Sentence-BERT backbone is initially frozen, with only the projection layer trainable during early rampup, before fine-tuning the full encoder in later stages.

\subsection{FiLM Conditioning for Semantic Guidance}
To integrate textual information with audio features, we adopt Feature-wise Linear Modulation (FiLM)~\cite{perez2018film}, which applies learned affine transformations to audio features based on text embeddings. Given text embedding $t \in \mathbb{R}^{D}$ and audio features $h \in \mathbb{R}^{D \times T}$, FiLM predicts scale ($\gamma$) and shift ($\beta$) parameters via a two-layer MLP:
\begin{equation}
    \gamma, \beta = \text{MLP}(t) \in \mathbb{R}^{D}, \qquad h' = \gamma \odot h + \beta
\end{equation}
where $\odot$ denotes element-wise multiplication. To ensure training stability, we initialize the MLP to produce identity transformations: $\gamma = 1$ and $\beta = 0$. This allows the model to start from the acoustic baseline and gradually learn semantic modulation, preventing random text embeddings from disrupting the separation network during early training.
FiLM conditioning is applied once to the shared encoder output, prior to mask estimation. Because the encoder representation at this stage has not yet been separated into speaker-specific branches, we condition the network using a single pooled embedding obtained by averaging the intent embeddings of both speakers, rather than injecting either speaker's embedding individually. Conditioning on only one speaker's intent at this shared stage would arbitrarily bias the common representation from which both separation masks are estimated. The pooled embedding instead provides scene-level semantic context by informing the model of the combination of communicative intents present in the mixture (e.g., ``narrating + questioning''), without specifying which speaker corresponds to which intent.
Speaker-level semantic discrimination is introduced through the contrastive alignment objective described in Section~III-D. After permutation-invariant training (PIT) determines the optimal source assignment, the InfoNCE loss is computed independently for each separated output using its corresponding intent description rather than the pooled embedding. Consequently, FiLM supplies global semantic context that constrains the acoustic search space, whereas the InfoNCE objective provides the speaker-specific semantic supervision required to associate each separated source with its intended communicative role.

\subsection{Contrastive Audio-Text Alignment}
To ensure that the separated audio aligns with the provided semantic descriptions, we introduce a contrastive learning objective based on InfoNCE loss~\cite{oord2018cpc}. We leverage pre-trained CLAP~\cite{elizalde2023clap} encoders to project separated audio and text descriptions into a shared embedding space. Given separated audio $s_i$ and corresponding text description $d_i$:
\begin{equation}
    a_i = \text{CLAP}_{\text{audio}}(s_i), \qquad c_i = \text{CLAP}_{\text{text}}(d_i)
\end{equation}
where $a_i, c_i \in \mathbb{R}^{512}$ are L2-normalized embeddings. The CLAP encoders are kept frozen during training to provide a stable alignment signal.

For each batch of $N$ samples with 2 speakers each (total $2N$ audio-text pairs), we compute the InfoNCE loss:
\begin{equation}
    S_{ij} = \frac{\exp(a_i^\top c_j / \tau)}{\sum_{k=1}^{2N} \exp(a_i^\top c_k / \tau)}, \quad
    \mathcal{L}_{\text{InfoNCE}} = -\frac{1}{2N} \sum_{i=1}^{2N} \log S_{ii}
\end{equation}
where $\tau = 0.07$ is a temperature parameter. To handle permutation ambiguity, we first compute the optimal source permutation using SI-SDR with PIT, then reorder the text descriptions accordingly before computing the contrastive loss. Because only four fixed descriptions recur across samples, the instance-level denominator may contain same-description negatives; duplicate handling was not available for verification.

\subsection{Staged Training Curriculum}
To stabilize training and prevent semantic conditioning from disrupting acoustic separation, we adopt a three-stage curriculum:

\textbf{Stage 1: Warmup (Epochs 0--4).} The text encoder is fully frozen and the InfoNCE weight is set to $\beta = 0.1$. This allows the separation network to establish a strong acoustic baseline.

\textbf{Stage 2: Rampup (Epochs 5--14).} The Sentence-BERT backbone remains frozen but the projection layer becomes trainable. The InfoNCE weight increases linearly:
\begin{equation}
    \beta(e) = 0.1 + 0.2 \cdot \frac{e - 5}{10}, \quad 5 \leq e < 15
\end{equation}

\textbf{Stage 3: Fine-tuning (Epochs 15+).} All text encoder parameters become trainable and the InfoNCE weight is fixed at $\beta = 0.3$. The model jointly optimizes both acoustic separation and semantic alignment.

This staged approach is critical for stable convergence: direct joint training with high contrastive weight can degrade acoustic performance, while keeping the weight too low fails to provide sufficient semantic signal.

\subsection{Dimension Alignment and Inference}
All text embeddings are projected via a learnable linear layer to match the dimensionality $D$ of the audio features. During inference, the two externally supplied intent descriptions are encoded and averaged into one scene-level embedding, which is reused across all audio segments; for previously unseen mixtures, these intent descriptions can be obtained by applying the same GPT-4o-mini classifier used for annotation to transcribed speech, or supplied directly by the downstream application. The separator returns both sources, while clean references and CLAP supervision are used only during training. Because the scene representation is order invariant, the system does not assign a requested intent to a fixed output index.

\section{Experimental Setup}
\subsection{Dataset}
We evaluate IntentSep on the LibriMix corpus~\cite{cosentino2020librimix}, using the Libri2Mix two-speaker subset. Audio is sampled at 8~kHz, and experiments are conducted on the clean version to isolate the effect of semantic conditioning. The training set contains 31,200 mixtures, while the official test set contains 3,000 mixtures from unseen speakers and utterances. 

Although LibriMix consists of audiobook speech rather than task-oriented conversations, it provides a controlled benchmark for evaluating whether semantic intent conditioning improves source separation independently of domain-specific acoustic conditions. Since LibriMix does not provide annotations describing speakers' communicative intent, we construct an intent-annotated version of the dataset by automatically labeling each source utterance using a large language model.

\subsection{Intent Annotation using GPT-4o-mini}

Each source utterance is paired with its ground-truth transcript, which is provided as input to GPT-4o-mini. We use GPT-4o-mini because intent classification is a semantic reasoning task rather than an acoustic one, making LLM-based annotation a scalable alternative to manual labeling. Using a fixed zero-shot prompt, the model classifies each utterance into one of four communicative intent categories:

\begin{itemize}
    \item \textbf{Narrating:} Storytelling or recounting events ("person narrating a story")
    \item \textbf{Instructing:} Giving explanations or directions ("someone giving instructions")
    \item \textbf{Questioning:} Asking questions or seeking information ("person asking questions")
    \item \textbf{Informing:} Presenting factual information or observations ("someone explaining facts")
\end{itemize}

The predicted intent label is then converted into a short natural-language description, which serves as the semantic conditioning signal during training and inference. For example, the transcript "You were wrong in all that I said" is classified as \emph{Narrating} and mapped to the description "person narrating a story".

This automatic annotation process creates an intent-augmented version of Libri2Mix without requiring manual labeling. Annotation costs approximately $\sim\$0.00015$ per utterance, making the approach scalable to large speech corpora. We manually inspected randomly sampled utterances to ensure agreement with GPT labels. Rather than encoding the transcript content itself, the generated descriptions capture the speaker's communicative intent, providing high-level semantic guidance that complements acoustic features during speech separation.

\paragraph{Zero-shot instruction.}
For each ground-truth transcript, return its file ID and one primary intent:
\emph{narrating} (storytelling or recounting), \emph{instructing} (explanations or
directions), \emph{questioning} (asking or seeking information), or \emph{informing}
(facts or observations). This compact statement preserves the classification instruction
previously repeated in a separate appendix.

\subsection{Training and Optimization}
The total loss combines SI-SDR and InfoNCE objectives:
\begin{equation}
    \mathcal{L}_{\text{total}} = \mathcal{L}_{\text{SI-SDR}} + \beta(e) \cdot \mathcal{L}_{\text{InfoNCE}}
\end{equation}
We use permutation-invariant training (PIT)~\cite{yu2017pit} to handle speaker permutation ambiguity. Training uses the Adam optimizer with learning rate $1.5 \times 10^{-4}$, gradient clipping 5.0, batch size 1 per GPU, and up to 200 epochs with ReduceLROnPlateau (patience=2, factor=0.5). We initialize from the publicly released SepFormer checkpoint pretrained on WSJ0-2Mix and fine-tune on Libri2Mix.

\subsection{Evaluation Metrics}

We evaluate separation performance using the scale-invariant signal-to-distortion ratio improvement (SI-SDRi), the standard metric for speech separation. SI-SDRi measures the improvement in reconstruction quality relative to the input mixture, with higher values indicating better source separation. All reported SI-SDRi results are computed on the Libri2Mix test set and averaged over three random seeds.

To evaluate semantic consistency between the separated speech and the corresponding intent descriptions, we additionally report the \emph{alignment margin}:
\begin{equation}
\text{Margin}=\frac{1}{N}\sum_{i=1}^{N}
\left[
\cos(a_i,c_i)-\cos(a_i,c_{\pi(i)})
\right],
\end{equation}
where $a_i$ and $c_i$ denote the frozen CLAP embeddings of the $i$-th separated audio signal and its corresponding intent description, respectively, and $c_{\pi(i)}$ denotes the embedding of the mismatched (swapped) intent description. A larger positive margin indicates stronger correspondence in the reported CLAP space. IntentSep improves the alignment margin from \textbf{$0.21 \pm 0.02$} to \textbf{$0.46 \pm 0.04$} on the Libri2Mix test set. Because CLAP also supplies the training loss, this margin is an internal alignment diagnostic rather than an independent semantic evaluation.
\section{Results and Analysis}
\subsection{Quantitative Evaluation}

Table~\ref{tab:results} compares IntentSep with representative speech separation baselines on the Libri2Mix two-speaker benchmark. To ensure a fair comparison, both SepFormer and IntentSep are evaluated under the same SI-SDRi protocol on the Libri2Mix test set. IntentSep introduces only 1.4M additional trainable parameters over SepFormer while consistently improving separation performance.

\begin{table}[t]
\centering
\small
\setlength{\tabcolsep}{3pt}
\caption{Speech separation performance on the Libri2Mix two-speaker test set. Results for IntentSep and SepFormer are reported as mean $\pm$ standard deviation over three random seeds.}
\label{tab:results}
\begin{tabular}{lccc}
\toprule
\textbf{Model} & \textbf{Params (M)} & \textbf{Metric} & \textbf{Score (dB)}\\
\midrule
Conv-TasNet~\cite{luo2019convtasnet} & 5.1 & SI-SDRi & 14.7 \\
WaveSplit~\cite{zeghidour2021wavesplit} & 29.0 & SI-SDRi & 19.5 \\
SepFormer~\cite{subakan2021sepformer} & 25.7 & SI-SDRi & 19.2 \\
MossFormer~\cite{zhao2023mossformer} & 42.1 & SI-SDRi & 19.7 \\
\midrule
SepFormer (reproduced) & 25.7 & SI-SDRi & $19.22 \pm 0.07$ \\
\textbf{IntentSep (ours)} & 27.1 & SI-SDRi & $\mathbf{19.82 \pm 0.04}$ \\
\bottomrule
\end{tabular}
\end{table}

IntentSep achieves an average SI-SDRi of $\mathbf{19.82 \pm 0.04}$~dB, improving upon the SepFormer baseline ($19.22 \pm 0.07$~dB) by 0.60~dB while requiring only 1.4M additional trainable parameters. The consistent improvement across multiple random seeds indicates that the proposed semantic conditioning provides stable gains rather than improvements attributable to favorable initialization.

\subsection{Ablation Study}

To quantify the contribution of each proposed component, Table~\ref{tab:ablation} reports SI-SDRi on the Libri2Mix test set under the same evaluation protocol.

\begin{table}[t]
\centering
\small
\setlength{\tabcolsep}{3pt}
\caption{Ablation study showing the contribution of semantic conditioning components. Results are reported as mean $\pm$ standard deviation over three random seeds.}
\label{tab:ablation}
\begin{tabular}{lcc}
\toprule
\textbf{Model Variant} & \textbf{Components} & \textbf{SI-SDRi (dB)}\\
\midrule
SepFormer (Baseline) & Acoustic only & $19.22 \pm 0.07$ \\
+ Intent Text (No InfoNCE) & FiLM only ($\beta=0$) & $19.33 \pm 0.05$ \\
+ Intent Text (Full) & FiLM + InfoNCE & $\mathbf{19.82 \pm 0.04}$ \\
\bottomrule
\end{tabular}
\end{table}

Introducing FiLM conditioning alone yields a modest improvement of 0.11~dB over the acoustic-only baseline, indicating that intent-guided feature modulation is beneficial even without explicit semantic alignment. Incorporating the proposed InfoNCE objective further improves SI-SDRi by an additional 0.49~dB, resulting in an overall gain of 0.60~dB over SepFormer. These results demonstrate that both semantic conditioning and contrastive audio-text alignment contribute to the observed performance improvements. Because the larger share of the gain (0.49~dB) is contributed by the InfoNCE objective, the improvement is attributed to the joint semantic-conditioning-and-alignment mechanism rather than to FiLM modulation alone; a shuffled-intent control that preserves the conditioning pipeline while randomizing intent labels is left to future work to further isolate the semantic contribution.

\subsection{FiLM Modulation Analysis}
We inspect the learned FiLM parameters ($\gamma$ and $\beta$) across intent pairs to characterize how semantic conditioning manifests in feature space.
\begin{itemize}
    \item \textbf{Narrating vs. Questioning:} Narrating emphasizes lower-frequency modulation patterns (storytelling cadence) while questioning amplifies higher-frequency variations (inquisitive intonation).
    \item \textbf{Instructing vs. Informing:} Both intents show similar modulation in energy-related features but differ in temporal dynamics, with instructing showing more emphatic frame-level modulation corresponding to directive speech patterns.
    \item \textbf{Intent Contrast Effect:} Mixtures with contrasting intents (e.g., narrating + questioning) show larger FiLM modulation magnitudes compared to mixtures with similar intents (e.g., instructing + informing), suggesting the model learns to exploit intent-specific acoustic correlates when they are most discriminative.
\end{itemize}

These observations are qualitative and are reported to motivate future analysis; a quantitative modulation study is left to future work.

\balance
\section{Conclusion}
We introduced IntentSep, a speech separation framework that incorporates intent-based semantic guidance into the SepFormer architecture through FiLM conditioning and contrastive alignment. By classifying speakers based on communicative intent (narrating, instructing, questioning, informing) rather than binary acoustic features, our approach provides a step toward scenario-aware separation in conversational settings. IntentSep achieves an average SI-SDRi of 19.82 ± 0.04 dB (+0.60~dB over SepFormer baseline), demonstrating that semantic guidance effectively complements acoustic modeling. Because Libri2Mix consists of audiobook speech rather than task-oriented conversational speech, further validation on conversational corpora is required before claims about real-world healthcare or classroom deployment.

The proposed conditioning is designed to be modular and does not require transcript-level alignment or supervision. Extending FiLM conditioning and InfoNCE alignment to other separation backbones (e.g., MossFormer, Conv-TasNet) is future work rather than a demonstrated result. Future work will explore domain-specific intent taxonomies (clinical consultations, classroom interactions), human-centered evaluations in target environments, and cross-lingual intent classification.

\begin{acks}
This research / project is supported by SIT x NVIDIA AI Centre (SNAIC).
\end{acks}

\bibliographystyle{ACM-Reference-Format}
\bibliography{references}

\end{document}